\documentclass[conference]{IEEEtran}
\usepackage[T1]{fontenc}
\usepackage[utf8]{inputenc}
\usepackage{amsmath,amssymb,graphicx,booktabs,tikz,cite,microtype}
\usetikzlibrary{arrows.meta}
\usepackage[hidelinks]{hyperref}
\definecolor{navy}{HTML}{184C77}
\definecolor{ocean}{HTML}{007865}
\definecolor{rust}{HTML}{B34716}
\title{Motion-Aware Geophone Sensing for Impact Detection and Localization on a Moving Punching Bag}
\author{\IEEEauthorblockN{Alexandra Enders}
\IEEEauthorblockA{endersa@umich.edu\\University of Michigan\\Ann Arbor, Michigan, USA}}
\begin{document}
\maketitle

\begin{abstract}
A hanging punching bag continues to vibrate and swing after a strike. A detector may count this residual response as a second punch, even when it correctly identifies every recording that contains a punch. We measured the effect of adding a six-axis inertial measurement unit (IMU) to three geophones mounted on the bag. The original and additional datasets yielded 448 usable trials with 609 labeled punches. We fitted class-balanced linear classifiers on 342 trials and retrospectively compared both systems on the same 106-trial test partition. We selected reference peaks using the recorded punch counts and visually verified their correspondence to the actual punches in every trial. Both systems detected all 147 visually validated reference peaks. The geophone-only system produced 23 excess alarms and classified 100 of 147 zones correctly (68.0\%). The motion-aware system produced two excess alarms and classified 140 zones correctly (95.2\%). Neither system triggered on the 30 no-punch trials. An ablation showed that both systems had 23 excess alarms after the same amplitude threshold; the fused system reached two only after adding its combined acceleration, vibration-strength, and recent-impact-history rule. The results support motion-aware features and temporal filtering for impact counting and zone localization, without attributing the full alarm reduction to the IMU alone.
\end{abstract}


\section{Introduction}\label{introduction}

A single punch can produce several large vibration peaks. In one recording from this study, a geophone-only detector fired at 2.69~s and again at 3.30~s. The protocol called for one punch. At the second peak a geophone still moved more than 1,500 analog-to-digital converter (ADC) counts from its local baseline. A detector that reports only whether the clip contains an impact would score this trial as a success. A punch counter would report twice the intended count.

Structural vibration sensors can capture activity without requiring people to wear equipment or stay within a camera's field of view. Prior systems have measured activity through pen floors, stadium structures, and residential floors~\cite{pignet,pigsense,vila,gait}. On a hanging bag the sensing surface itself moves through a large arc. The initial strike excites local deformation and sets the whole bag in motion. A later strike can arrive while the bag is still rotating or reversing direction. The vibration measured at each geophone then depends on both the new impact and the state left by earlier ones.

We ask two questions. Can a bag-mounted inertial measurement unit (IMU) reduce false detections during motion? Can it improve identification of the struck zone, particularly for later punches in a sequence? The IMU can respond directly to the punch as well as to the swing. We therefore use its readings as inputs to an event classifier and a decision rule. We do not estimate a separate, motion-free vibration waveform.

Our experiment compares two systems that share the same candidate times, recording splits, and six location labels. We examine alarms on motion-only trials separately from excess alarms in punch sequences. We also replay the detection stages individually to distinguish the effect of adding inertial features from that of applying an additional alarm filter.

\section{Related Work}
\subsection{Structural vibration sensing}
PigNet monitored animal activity through vibration in pig pens~\cite{pignet}. PigSense extended this approach to longer-term activity and health monitoring under commercial farm conditions~\cite{pigsense}. Both studies illustrate the importance of the mechanical path between an activity and its sensors. ViLA used audio pretraining to reduce the amount of labeled stadium vibration data needed for crowd monitoring~\cite{vila}. GaitVibe+ used temporary cameras to improve vibration-based footstep localization~\cite{gait}. The latter study highlights the distinction between spatial labels and contact timing. Our protocol specifies the target sequence; we locate impact events from geophone candidates and visually verify the corresponding peaks in the recorded waveforms rather than treating the punch cues as contact timestamps.

\subsection{Inertial references for motion interference}
Ye et al.~used accelerometer measurements to address motion artifacts in optical heart-rate monitoring~\cite{ye}. Lee et al.~studied gyroscopes for the same problem~\cite{lee}. In handheld radar, Yoon et al.~used inertial measurements to compensate for hand motion~\cite{yoon}, and Wang et al.~studied frequency-domain separation of platform motion and cardiac signals~\cite{wang}. These studies motivate recording both linear acceleration and angular velocity.

A punch differs from a disturbance imposed on a sensor observing an independent source. The motion of the bag carries information about where and how the punch landed. Subtracting every component correlated with the IMU could remove information needed for localization. We preserve signed changes along individual axes and compare them with features derived from the three geophones.

\section{Instrumented Punching Bag}
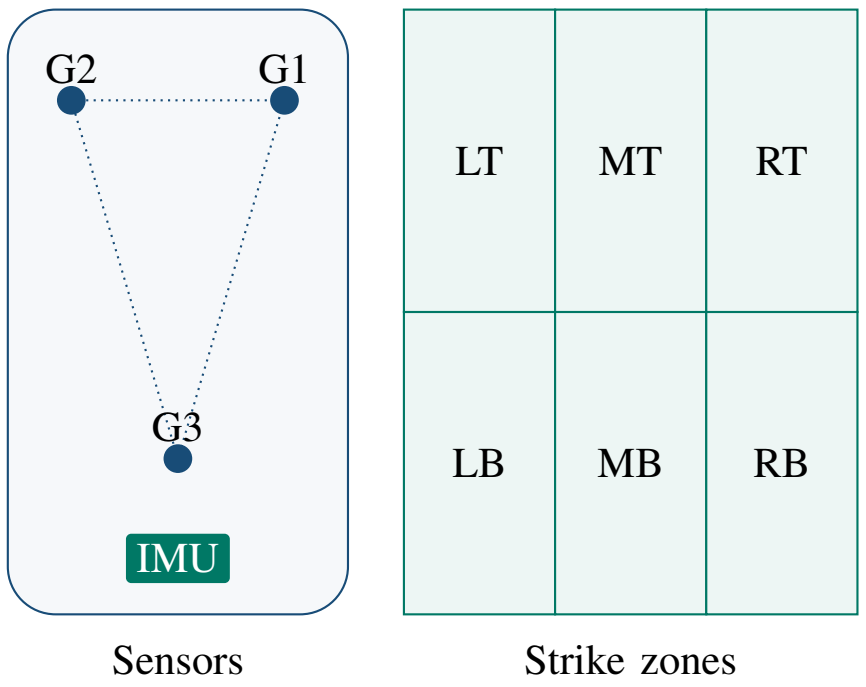
\begin{figure}[t]
\centering
\begin{tikzpicture}[font=\footnotesize,x=1cm,y=1cm]
\draw[rounded corners=9pt,fill=navy!4,draw=navy] (0,0) rectangle (2.25,4);
\draw[navy,densely dotted] (.42,3.4)--(1.83,3.4)--(1.125,1.03)--cycle;
\foreach \x/\y/\n in {.42/3.4/G2,1.83/3.4/G1,1.125/1.03/G3}{
 \fill[navy] (\x,\y) circle(2.7pt);
 \node[above,inner sep=3pt] at (\x,\y) {\n};}
\node[fill=ocean,text=white,rounded corners=1pt,inner sep=2pt] at (1.125,.37) {IMU};
\foreach \x/\n in {0/L,1/M,2/R}{
 \foreach \y/\h in {0/B,1/T}{
  \draw[draw=ocean,fill=ocean!7] (2.62+\x,2*\y) rectangle ++(1,2);
  \node at (3.12+\x,1+2*\y) {\n\h};}}
\node at (1.125,-.30) {Sensors};
\node at (4.12,-.30) {Strike zones};
\end{tikzpicture}
\caption{Sensor positions and target labels viewed from the front. Zone codes combine left (L), middle (M), or right (R) with top (T) or bottom (B). Distances are schematic.}
\label{fig:prototype}
\end{figure}

\subsection{Geometry and labels}
Geophones G1 and G2 sit at the upper right and upper left of the bag, approximately 22.9~cm apart. G3 lies on the centerline about 68.6~cm below their midpoint. The IMU is mounted approximately 10.2~cm below G3 (Fig.~\ref{fig:prototype}). These placements provide two upper measurements but only one lower measurement. The IMU samples local motion near the bottom of the bag, which can differ from motion at the top.

Each punch has one of six target labels and a nominal soft or hard intensity. Two strikes aimed at the same zone share the same location label regardless of technique. The experiment measures categorical location accuracy. The intensity instructions provide no calibration in newtons.

\subsection{Acquisition and synchronization}
Each ESP8266-based GeoMCU node~\cite{geomcu} samples its geophone at 500~Hz. An ESP32 reads three acceleration and three angular velocity channels from an LSM6DS3-family IMU at approximately 100~Hz. We omit magnetometer readings. A Raspberry Pi hosts the MQTT broker and records the four streams. The geophone nodes transmit samples in batches, so packet arrival time cannot identify the time of every sample.

The collector uses clock-offset exchanges to express device timestamps on the Pi's monotonic clock. The operator ends a recording with the space bar. The collector accepts samples from late packets only when their corrected timestamps fall within the original recording interval. Raw packets, per-sensor samples, attempt numbers, and quality flags remain available for inspection. We required synchronized timestamps for all four streams in each analyzed trial. This removes trials with reception-time fallback but does not establish a bound on residual clock error.

\begin{figure*}[t]
\centering
\resizebox{.98\textwidth}{!}{\input{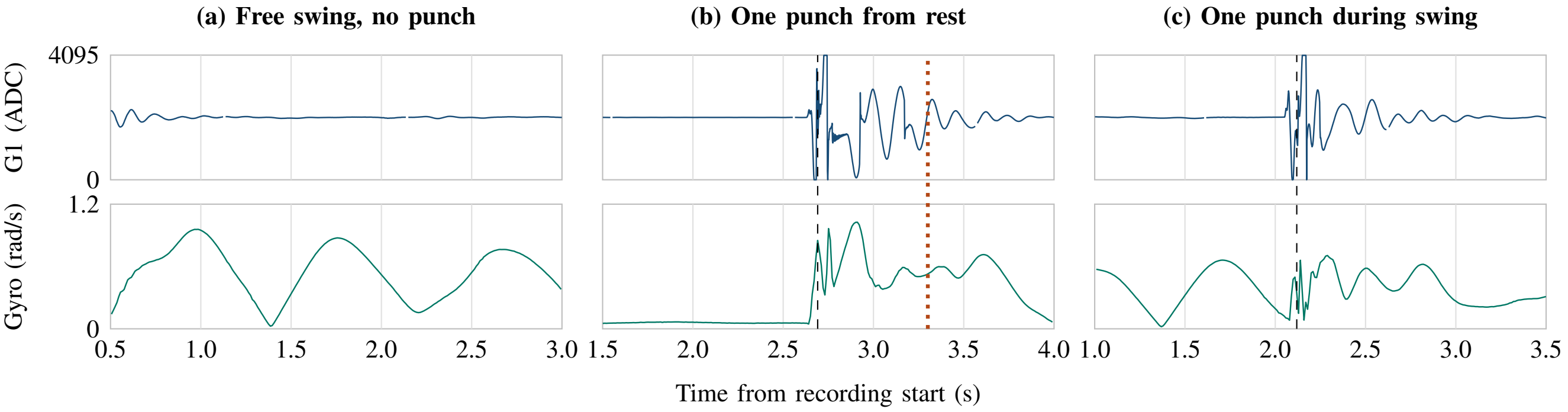}}
\caption{G1 signal in ADC counts (upper row) and angular speed (lower row). Each row uses a common scale across trials. Panels show (a) a strong forward/backward swing without contact, (b) a hard middle-top strike from rest, and (c) the same target and intensity during a swing. Black dashed lines mark alarms from both systems. The rust dotted line at 3.30~s in (b) marks an additional geophone-only alarm. Each panel shows 2.5~s of a different trial. Small gaps in the traces indicate missing samples.}
\label{fig:signals}
\end{figure*}

\section{Data Collection and Evaluation Protocol}
\subsection{Trial design and exclusions}
The original dataset included held-steady singles, singles released to swing after the strike, pairs of punches, and intervals without punches. The pairs covered all $6\times6$ ordered zone combinations, including repeated targets, with two trials per intensity. The additional dataset added held-steady repetitions, strikes on an already-moving bag, mixed-intensity pairs, four-punch sequences, and moving negatives. The operator set the bag in motion before recording the moving negatives. These included forward/backward, lateral, circular, and decelerating motion. Figure~\ref{fig:signals} illustrates the contrast between free motion and an impact superimposed on motion.

We used one accepted attempt per trial. Of 296 accepted original recordings, we excluded one incorrectly performed twist and one two-punch trial with incomplete IMU synchronization. Of 156 accepted additional recordings, we excluded one suspected target error on a held-steady single and one motion-only trial with IMU timing fallback. This yielded 294 original and 154 additional trials (Table~\ref{tab:split}). Their untrimmed recording intervals totaled 44.6~min. The median duration was 5.31~s (range 3.24--25.24~s).

\begin{table}[t]
\caption{Usable recordings and labeled punches in the main datasets}
\label{tab:split}
\centering\footnotesize
\begin{tabular}{@{}lrrrr@{}}
\toprule
&\multicolumn{2}{c}{Trials}&\multicolumn{2}{c}{Punches}\\
\cmidrule(lr){2-3}\cmidrule(l){4-5}
Condition & Train & Test & Train & Test\\
\midrule
Held steady &71&0&71&0\\
Single from rest &24&12&24&12\\
Already swinging &17&7&17&7\\
Same-intensity pair &107&36&214&72\\
Mixed-intensity pair &34&14&68&28\\
Four punches &17&7&68&28\\
No punch &72&30&0&0\\
\midrule
Total &342&106&462&147\\
\bottomrule
\end{tabular}
\end{table}

\subsection{Preprocessing and partitioning}
We cropped held-steady training copies 100~ms after the strongest geophone reference peak and trimmed the first second of twist and circular-twist negatives. All other trials retained their recorded intervals. We kept whole recordings together, including all windows and all punches in a sequence. The original dataset used its preassigned groups. The additional dataset used a seeded shuffle (507) within phase and target-sequence or negative-motion groups to select approximately 30\% of each phase for testing. We then placed all 71 usable held-steady singles in training. The reported test metrics therefore describe unrestrained conditions. This partition was used for a retrospective within-dataset comparison, not a prospective evaluation of a fully prespecified pipeline.

The two datasets contributed 358 and 251 punches, respectively. The 609 labels comprised 303 soft and 306 hard strikes. In the order LT, MT, RT, LB, MB, RB, the counts were 106, 134, 109, 86, 86, and 88. The held-out test split contained 73 soft and 74 hard strikes.

\subsection{Reference peaks and scoring}
A cue tells the operator when to strike, but it does not timestamp fist contact. For a recording with $K$ prescribed punches, we first select the $K$ highest-ranked geophone candidates, sort them by time, and assign the recorded zone sequence in order. The operator then visually inspected the waveforms for every trial and confirmed that all selected reference peaks corresponded to actual punches, rather than residual vibration peaks. A negative recording has no references. The detector itself scores all candidates without access to $K$ or the target labels.

An emitted alarm at a reference candidate is a true positive (TP). An untriggered reference is a false negative (FN), and any other emitted alarm is a false positive (FP). Matching uses the identity of the candidate, so there is no separate time tolerance. We report event precision, recall, and F1 using these counts. We also report excess alarms in punch recordings and the number of alarms per scanned minute of moving negatives. Classifying an entire recording as positive whenever it contains any alarm gives a separate clip-level metric.

The localizer predicts a zone at each reference peak. We report the fraction of correct labels and the unweighted mean of the six one-versus-rest F1 scores. Both systems triggered at every visually verified test reference, so the correct-zone counts also describe detected punches. The event recall reported here is measured against these manually validated reference peaks; the analysis does not report an independently instrumented contact-time error or real-time latency.

\section{Motion-Aware Impact Inference}
\subsection{Candidate extraction}
Let $g_i[n]$ denote the raw ADC value of sensor $i$. We take first differences $d_i[n]=g_i[n]-g_i[n-1]$, setting the difference to zero at the first sample and after gaps exceeding 4.5~ms. At 10~ms steps we calculate the combined vibration score
\begin{equation}
 S(t)=\left(\sum_{i=1}^{3}\operatorname{RMS}_{[t-20,t+20)}(d_i)^2\right)^{1/2},
 \label{eq:energy}
\end{equation}
where time offsets in the feature definitions are in milliseconds. We scan only where the four channels have common coverage, reserving 390~ms before the first center and 320~ms after the last (80~ms after for cropped training copies). In descending score order we retain centers separated by at least 600~ms, preventing multiple peaks from the same vibration response from becoming adjacent event candidates. None of the collected punch combinations had an inter-punch interval shorter than 600~ms.

For each retained center $p$, we estimate an onset $s$ by walking backward from $p$ for at most 140~ms while the preceding score exceeds $\max(3,0.07 S(p))$. The algorithm uses this onset to align features. It reports the center $p$ as the event time.

\subsection{Feature sets and fitting}
For each geophone, we compute the RMS of $d_i$ over the first 45~ms from $s$, the RMS of $d_i$ in the 40~ms window centered at $p$, and the standard deviation of $g_i$ from $s$ through $p+80$. We transform each nonnegative statistic $x$ using $\log(1+x)$. Two differences between transformed onset RMS values, G1 minus G2 and G3 minus G2, bring the total to 11 features. This representation encodes relative vibration strengths without estimating propagation speed or triangulating arrival times.

The fused model adds 10 IMU features. We use a pre-impact interval $[s-250,s-40)$ and a response interval $[s+20,p+80)$. Each interval contributes the root sum of the three acceleration variances and the root sum of squared gyroscope RMS values, both log-transformed as above. We also take the signed response-minus-baseline difference of each of the six channel means. The signed features preserve direction even when two impacts have similar acceleration magnitudes.

Each sensor configuration uses two linear softmax classifiers, one binary detector and one six-class localizer. The detector trains on 462 labeled reference candidates and 675 candidates from no-punch recordings. Unmatched candidates in punch recordings do not serve as training negatives. The localizer trains on the 462 reference punches. We standardize each feature using its training mean and population standard deviation and minimize
\begin{equation}
  -\sum_{j=1}^{N}\frac{\log P(y_j\mid\mathbf{x}_j)}{C\,n_{y_j}}
  +\frac{0.025}{2}\lVert W\rVert_F^2 ,
\end{equation}
where $C$ is the number of classes, $n_c$ the training count of class $c$, and $W$ excludes intercepts. Each class thus contributes equal total weight. The implementation starts at zero and performs 260 full-batch gradient steps. With sample weights $w_j=1/(C n_{y_j})$ and an intercept included in $\tilde{\mathbf{x}}_j$, the step size is $(0.5\sum_j w_j\|\tilde{\mathbf{x}}_j\|^2+0.025)^{-1}$.

\subsection{Alarm decisions}
Both detectors require a punch score of at least 0.5 and at least one geophone sample more than 1,000 ADC counts from its channel's local baseline. Specifically, with $b_i$ the median of $g_i$ over $[p-250,p-100)$, we require
\begin{equation}
 A(p)=\max_{i=1,2,3}\ \max_{t\in[p-80,p+80)}
        |g_i(t)-b_i| > 1000.
\end{equation}
This rule leaves the scoring references unchanged.

The fused system also computes $D(p)$, the maximum Euclidean distance between the acceleration vector and its pre-impact mean over $[s-10,p+80)$. It retains a candidate if $D(p)\geq5$~m/s$^2$ or $S(p)\geq250$ ADC counts per sample. If another alarm was accepted in the preceding 1.5~s, we raise each threshold to the larger of its floor and a fraction of that previous alarm's strength. The fraction for $S$ is 0.40. For $D$ it is 0.50 after a predicted upper-zone strike and 0.30 otherwise. Only accepted alarms update the history.

We selected the floors and general history fractions using three trial-grouped folds of the training data, prioritizing retention of reference candidates before reducing other alarms. The upper-zone fraction was set to 0.50. Other design choices---including the 600~ms candidate spacing, placement of held-steady trials in training, and the 1,000-count amplitude rule---were finalized after examining earlier model outputs. Thus, although classifier coefficients were fitted using training trials only, the complete analysis procedure was not prespecified before the earlier output review. We report the resulting test-partition metrics as a retrospective within-dataset comparison, not as prospective validation of a locked pipeline.

\section{Results}
\subsection{Counting punches}
On the retrospective test partition, both systems correctly identified all 76 recordings containing punches and all 30 recordings without punches. Counting individual events revealed a difference that recording-level accuracy concealed (Table~\ref{tab:main}). The geophone detector emitted 170 alarms for 147 references. The fused detector emitted 149. Both detected every reference, so the 21 fewer alarms represent a 91.3\% reduction in false positives.

\begin{table}[t]
\caption{Retrospective comparison on the same 106 test-partition trials. G denotes three geophones.}
\label{tab:main}
\centering\footnotesize
\begin{tabular}{@{}lrr@{}}
\toprule
Metric & G & G + IMU\\
\midrule
Correct zones &100/147 (68.0\%)&140/147 (95.2\%)\\
Missed reference punches &0/147&0/147\\
False positives &23&2\\
Punch trials with excess alarms &21/76&2/76\\
No-punch trials with alarms &0/30&0/30\\
\midrule
Event precision &86.5\%&98.7\%\\
Event recall &100\%&100\%\\
Event F1 &0.927&0.993\\
Zone macro F1 &0.654&0.954\\
All reference zones correct in trial &40/76&69/76\\
\bottomrule
\end{tabular}
\end{table}

The 27 moving no-punch trials provided 182.1~s of scanned time. Both systems produced zero alarms per minute over that interval. The other three negative recordings were stationary. Thus the observed benefit concerned repeated alarms after a punch. The data provide no evidence of a difference during uninterrupted free swing.

Of the 23 excess geophone alarms, seven occurred in same-intensity pairs, seven in mixed-intensity pairs, and seven in four-punch sequences. The remaining two occurred in single-punch trials. The fused system produced one excess alarm after a mixed-intensity pair and one after a four-punch sequence.

\subsection{Which decision reduced excess alarms?}
We replayed the 106 test-partition recordings using the fitted classifier weights and progressively enabled the final decision rules (Table~\ref{tab:ablation}). The classifiers alone produced 39 excess alarms with geophones and 35 with geophones plus IMU. Applying the same amplitude check reduced these counts to 23 for \emph{both} configurations. Only after the fused system also applied its combined acceleration, vibration-strength, and recent-impact-history rule did its count fall from 23 to two. Thus, the 21-alarm improvement at this stage is attributable to the \emph{combined} motion-aware and temporal rule, not to the IMU features alone. This ablation does not separately quantify the effects of inertial information and recent-impact history.

\begin{table}[t]
\caption{Excess alarms as each decision rule is enabled. All stages missed zero references and triggered on zero no-punch trials.}
\label{tab:ablation}
\centering\footnotesize
\begin{tabular}{@{}lrr@{}}
\toprule
Cumulative decision rules & G & G + IMU\\
\midrule
Classifier score $\geq 0.5$ &39&35\\
Add $A(p)>1000$ counts &23&23\\
Add motion and recent alarm history & --- &2\\
\bottomrule
\end{tabular}
\end{table}

Figure~\ref{fig:signals}(b) illustrates why amplitude alone can mislead. At 2.691~s the acceleration change was 11.62~m/s$^2$ and the vibration score was 1,433 counts per sample. Just 610~ms later, a second candidate still deviated from baseline by 1,573 counts. Its acceleration change had fallen to 4.01~m/s$^2$ and its vibration score to 84 counts per sample. Both fell below even the minimum thresholds, so the fused system counted one punch.

\subsection{Six-zone localization}
Adding inertial features improved zone accuracy by 27.2 percentage points. To quantify uncertainty, we resampled the 76 punch trials with replacement 10,000 times (seed 507). Each draw retained every punch in a trial and both models' predictions. We recomputed the difference in pooled accuracy for each draw. The 95\% percentile interval was 20.0 to 34.9 percentage points. This interval describes variation across the recorded trials conditional on the labels, trained models, and final decision procedure; it does not account for earlier choices of rules or partition.

\begin{table}[t]
\caption{Correct zones per reference punch. Each block partitions the same 147 punches by a different characteristic.}
\label{tab:groups}
\centering\footnotesize
\begin{tabular}{@{}lrr@{}}
\toprule
Condition & G & G + IMU\\
\midrule
Single from rest &11/12&12/12\\
Single while swinging &4/7&6/7\\
Same-intensity pair &46/72&70/72\\
Mixed-intensity pair &20/28&26/28\\
Four punches &19/28&26/28\\
\midrule
First punch, including singles &58/76&73/76\\
Later punch &42/71&67/71\\
\midrule
Soft &59/73&70/73\\
Hard &41/74&70/74\\
\midrule
Top &70/88&84/88\\
Bottom &30/59&56/59\\
\midrule
Original dataset &57/84&82/84\\
Additional dataset &43/63&58/63\\
\bottomrule
\end{tabular}
\end{table}

The largest gains appeared on hard strikes, bottom targets, and later punches (Table~\ref{tab:groups}). For example, the fused classifier correctly located 67 of 71 later punches, compared with 42 for geophones alone. On soft strikes the difference was 11 punches, compared with 29 on hard strikes. These groups overlap, so the counts cannot establish independent effects of intensity, position, and sequence order.

\begin{table}[t]
\caption{Zone confusion counts for G / G + IMU. Rows give intended zones and columns give predictions. Bold cells mark correct labels.}
\label{tab:confusion}
\centering\footnotesize
\setlength{\tabcolsep}{3.5pt}
\begin{tabular}{@{}lrrrrrrr@{}}
\toprule
& LT & MT & RT & LB & MB & RB & Total\\
\midrule
LT & \textbf{23/26} & 3/0 & 0/0 & 0/0 & 0/0 & 0/0 & 26\\
MT & 4/0 & \textbf{23/32} & 3/2 & 2/0 & 1/0 & 1/0 & 34\\
RT & 1/0 & 2/2 & \textbf{24/26} & 0/0 & 0/0 & 1/0 & 28\\
LB & 3/0 & 7/0 & 0/1 & \textbf{7/18} & 3/1 & 0/0 & 20\\
MB & 1/0 & 7/0 & 0/0 & 1/0 & \textbf{7/18} & 3/1 & 19\\
RB & 0/0 & 0/0 & 2/0 & 0/0 & 2/0 & \textbf{16/20} & 20\\
\bottomrule
\end{tabular}
\end{table}

The geophone classifier assigned seven left-bottom and seven middle-bottom strikes to middle-top (Table~\ref{tab:confusion}). The fused classifier made neither error. Four of its seven errors were exchanges between middle-top and right-top. One possible explanation for the improvement at lower targets is that the IMU measures directional motion near G3, where a single geophone provides less spatial information than the upper pair. Testing this explanation would require varying the sensor placement.

\section{Discussion and Future Work}
\subsection{Transfer across bag types}
A central open question is whether the same thresholds and zone classifier work across different types of punching bags. Differences in fill, shell stiffness, mass, and suspension can change how quickly vibrations decay and how strongly a strike moves the bag. A longer decay could cause repeated alarms, while stronger damping could push valid impacts below the amplitude threshold. A useful next experiment would record the same six targets and motion conditions on bags with different constructions, then hold out each bag type in turn. Reporting performance with fixed thresholds before recalibration would show how much adjustment each type requires.

\subsection{Sensor range and clipping}
The geophone front ends were designed for weaker vibrations than those generated by direct punches. Even at the minimum gain of $1\times$, signals frequently reached the limits of the 12-bit ADC. We counted samples at or below 10 or at or above 4,085 as near the rails. The data collector issues a warning when more than \textbf{5\%} of samples in a full recording are near a rail; this threshold controls collection-time warnings, not whether a trial is automatically excluded. For a more focused analysis of saturation \emph{during the punch}, we separately applied a stricter 2\% near-rail criterion to each channel's 160~ms impact window. The whole-recording warning and the impact-window analysis therefore serve different purposes.

Using the 2\% impact-window criterion, 145 of 147 test impacts (98.6\%) had at least one channel near the rails. Geophones alone correctly localized 99 of those 145 impacts and the fused model localized 138. The remaining two windows yielded one and two correct predictions, respectively. With only two less-clipped examples, these recordings do not isolate clipping's effect on accuracy. Saturation can hide relative amplitude differences that may help distinguish strike locations, particularly for hard punches near the upper sensors. A useful hardware extension would use a geophone and analog front end with \emph{greater usable dynamic range}: adequate resolution for weak vibrations, but more headroom before strong strikes saturate. Simply increasing sensitivity at the existing ADC range would make clipping worse. A comparison should measure both near-rail fractions on hard impacts and detection rates on soft impacts.

\subsection{Interpreting detection performance}
The punch references were manually checked against the waveforms for every recorded trial, and every selected reference peak was confirmed as a real punch. The 600~ms candidate separation matched the collected combinations, none of which contained closer punches. The present analysis uses an offline candidate-ranking procedure; it establishes event-count and six-zone accuracy on the recorded test split, not end-to-end live-system latency.

\section{Conclusion}
In the retrospective test partition of 147 punches with visually verified reference peaks, adding inertial features increased correctly localized strikes from 100 to 140. Both detectors found every reference punch. After both systems reached 23 excess alarms under the same amplitude check, the fused system's \emph{combined} acceleration, vibration-strength, and recent-impact-history filter reduced that count to two. The counting improvement concerned residual responses after punches, while both systems remained silent during recorded no-punch trials. Future work should evaluate other bag constructions and a wider-dynamic-range geophone acquisition chain that can capture soft impacts without saturating on hard ones.

\IEEEtriggeratref{6}
\bibliographystyle{IEEEtran}
\bibliography{references}
\end{document}